\documentclass[twocolumn]{aastex7}

\usepackage{latexsym}
\usepackage{amsmath}
\usepackage{graphicx}
\usepackage{longtable,booktabs}
\usepackage{natbib}
\usepackage{CJK}

\begin{document}

\title{GRB 261010A: Evidence for a Compact Binary Merger Origin of a Long Gamma-Ray Burst}
\tighten

\correspondingauthor{Pak-Hin Thomas Tam}
\email{tanbxuan@mail.sysu.edu.cn}

\author[0009-0007-0686-3906,sname='Zhu',gname='Si-Yuan']{Si-Yuan Zhu}
\affiliation{School of Physics and Astronomy, Sun Yat-Sen University, Zhuhai 519082, China}
\affiliation{CSST Science Center for the Guangdong-Hong Kong-Macau Greater Bay Area, Sun Yat-sen University, Zhuhai 519082, China}
\email{zhusy37@mail2.sysu.edu.cn}

\author[0000-0002-5936-8921]{Fu-Wen Zhang}
\affiliation{College of Physics and Electronic Information Engineering, Guilin University of Technology, Guilin 541004, China}
\affiliation{Key Laboratory of Low-dimensional Structural Physics and Application, Education Department of Guangxi Zhuang Autonomous Region, Guilin 541004, China}
\email{fwzhang@pmo.ac.cn}

\author[0009-0003-8397-4125]{Hui-Ying Deng}
\affiliation{School of Physics and Astronomy, Sun Yat-Sen University, Zhuhai 519082, China}
\affiliation{CSST Science Center for the Guangdong-Hong Kong-Macau Greater Bay Area, Sun Yat-sen University, Zhuhai 519082, China}
\email{denghy59@mail2.sysu.edu.cn}

\author[0000-0002-1262-7375]{Pak-Hin Thomas Tam}
\affiliation{School of Physics and Astronomy, Sun Yat-Sen University, Zhuhai 519082, China}
\affiliation{CSST Science Center for the Guangdong-Hong Kong-Macau Greater Bay Area, Sun Yat-sen University, Zhuhai 519082, China}
\email{tanbxuan@mail.sysu.edu.cn}

\begin{abstract}
Merger-driven long gamma-ray bursts (Type I-L GRBs) have recently been proposed as a distinct population.
However, only a few Type I-L GRBs are firmly established.
GRB 261010A is a long GRB detected by Fermi/GBM.
Similar to GRB 211211A, GRB 261010A is characterized by a short precursor emission (PE) followed by a short quiescent episode (QE) before the main emission (ME) sets in.
The ME exhibits negligible spectral lags, while both the PE and ME have short variability; these are typical Type I GRB features.
The proposed $E_{\rm p,ME}$-precursor index ($EPI$), an indicator based solely on the prompt emission, is $6.81^{+0.185}_{-0.188}$ for GRB 261010A, placing this burst within the bulk of merger-driven GRBs.
The $E_{\rm p,z}$--$E_{\rm iso}$, $EH$--$T_{\rm 90,z}$, and $SVM$--$T_{\rm 90,z}$ diagnostics place the PE and ME among Type I GRBs over the range $0.001\le z\le10$.
Its two candidate hosts at redshifts of 0.07 and 0.785 have projected offsets of 34.5~kpc and 16~kpc, respectively, much larger than those for typical collapsar-driven bursts; this provides supporting evidence consistent with a merger origin.
Taken together, these results support GRB 261010A as a Type I-L GRB candidate, and we expect deep near-infrared and optical observations to reveal its kilonova.
\end{abstract}


\section{Introduction} \label{sec:introduction}
Gamma-ray bursts (GRBs) are the most luminous explosions in the Universe \citep{2002ARA&A..40..137M}.
Traditionally, GRBs have been classified into long-duration GRBs (LGRBs; $T_{90} > 2$ s) and short-duration GRBs (SGRBs; $T_{90} < 2$ s; \citealt{1993ApJ...413L.101K}).
This phenomenological dichotomy was long believed to reflect two distinct progenitors \citep{2009ApJ...703.1696Z}, with Type I GRBs originating from the merger of compact binaries \citep{1986ApJ...308L..43P,1992ApJ...395L..83N} and Type II GRBs originating from the collapse of massive stars \citep{1993ApJ...405..273W,1999ApJ...524..262M}.
Observational evidence supporting this distinction includes the association of LGRBs with Type Ic supernovae (SNe; \citealt{1998Natur.395..670G,2003ApJ...591L..17S}) and of SGRBs with gravitational waves (GWs) and kilonovae (KNe; \citealt{2017PhRvL.119p1101A,2017ApJ...848L..14G}).


However, this picture has been increasingly challenged by recent observations of events that are clearly at odds with the traditional association.
The short-duration GRB 200826A is associated with SN, implying a collapsar origin \citep{2021NatAs...5..917A}, whereas the long-duration GRB 211211A and GRB 230307A are associated with KNe \citep{2022Natur.612..223R,2022Natur.612..232Y,2024Natur.626..737L,2024Natur.626..742Y}.
Merger-driven and collapsar-driven bursts may differ in their energetics, jet structure, and circumburst environments, and a secure identification of the origin is a prerequisite for testing such differences and for investigating the physical processes associated with each progenitor.
Although the smoking gun for the origin of a GRB is the detection of an associated SN, KN, or GW signal, identifying them requires dedicated follow-up observations that are limited by the telescope availability and by the time needed to localize the burst.
In fact, the origin of only a small fraction of GRBs has been confirmed in this way.
Therefore, origin diagnostics based solely on the prompt emission are particularly valuable.


A series of machine-learning studies have addressed this problem \citep{2020ApJ...896L..20J,2024ApJ...974...55D,2024MNRAS.532.1434Z,2025A&A...702A.173Z}.
In particular, \citet{2026ApJ..1003..142Z} used t-SNE and UMAP to separate Type I GRBs, including the Type I-L subclass, from Type II GRBs, and introduced the $E_{\rm p,ME}$-precursor index ($EPI$), with most Type I GRBs having $EPI>6.2$.
Thus, the origin of a GRB with PE can be inferred from its prompt emission alone.


Fermi/GBM triggered GRB~261010A and reported a duration $T_{90}=53.5\pm2.1$ \citep{2020ApJ...893...46V}, which is a typical LGRB and implies a collapsar origin under the traditional classification.
However, its light curve shows a short PE, a short quiescent episode (QE), a bright ME lasting slightly more than 2~s, and a long EE, making it a three-episode GRB with temporal properties similar to those of typical long Type I GRBs \citep{2025ApJ...979...73W,2025MNRAS.541.3236Z}.
We obtain $EPI=6.81$ for GRB~261010A, well within the Type I region, supporting it as a Type I GRB candidate.

Subsequent multi-band follow-up observations confirmed the X-ray and optical afterglow but found no confirmed near-infrared or radio counterpart.
Two nearby galaxies have been proposed as possible associations for GRB~261010A.
LEDA 1781464 at $z_{\rm host}=0.07$ lies at a projected offset of 34.5~kpc and has a chance-association probability of $\sim$1\% \citep{2026GCN.45912....1C}.
A galaxy at $z_{\rm host}=0.785\pm0.001$, identified spectroscopically with GTC/OSIRIS+, lies at a projected offset of 16~kpc and has also a corresponding chance-association probability of $\sim$1\% \citep{2026GCN.45912....1C,2026GCN.45928....1C}.
Both larger projected offsets are compatible with a merger origin \citep{2020ApJ...897..154L}.


In this work, we present a detailed temporal and spectral analysis of the prompt emission of GRB 261010A and propose it as a Type I-L GRB candidate.
The paper is organized as follows.
In Section~\ref{sec:data}, we describe the observations and the data reduction.
In Section~\ref{sec:prompt}, we show the results of the temporal and spectral analyses.
In Section~\ref{subsec:origin}, we discuss the origin of GRB 261010A.
Finally, we present the conclusions in Section~\ref{sec:conclusions}.

\section{Observations and Data Reduction} \label{sec:data}

GRB 261010A triggered the Fermi Gamma-ray Burst Monitor (GBM; trigger id = 261010804) at 19:17:03 UT (T0) on 2026 October 10.
The prompt emission was simultaneously detected by the Swift/BAT, Konus-Wind, GRID, and Glowbug.
Fermi/GBM measured $T_{90}=53.5\pm2.1$~s in the 50--300 keV band, consistent with reports from other instruments, classifying it as a LGRBs.

The Fermi/GBM consists of 12 NaI and two BGO detectors \citep{2009ApJ...702..791M}.
GRB 261010A triggered NaI detectors n0, n1, and n3, along with BGO detector b0, which were selected for the temporal and spectral analyses.

We utilize the Time-Tagged Event (TTE) data from the GBM to perform temporal and spectral analysis within the range of 8 keV to 40 MeV.
The light curves in the 8--1000 keV energy range were extracted using the standard fermi tool for Python \texttt{GBM Data Tools}.
The same package was also used to generate the data products required for the spectral analysis from the TTE data.
We employed the Bayesian blocks algorithm to determine the optimal change points of light curves and estimate their 1$\sigma$ uncertainties \citep{2013ApJ...764..167S}.
We performed spectral fitting with \texttt{PyXspec} in \texttt{HEASOFT}, using the energy ranges of 10--900 keV for NaI (excluding 30--40 keV) and 0.3--40 MeV for BGO.

\section{Prompt Emission Analysis} \label{sec:prompt}
\subsection{Temporal Analysis} \label{subsec:prompt-temporal}
\subsubsection{Light Curve and Duration} \label{subsubsec:duration}

\begin{figure}[htb!]
	\centering
	\includegraphics[angle=0,scale=0.38]{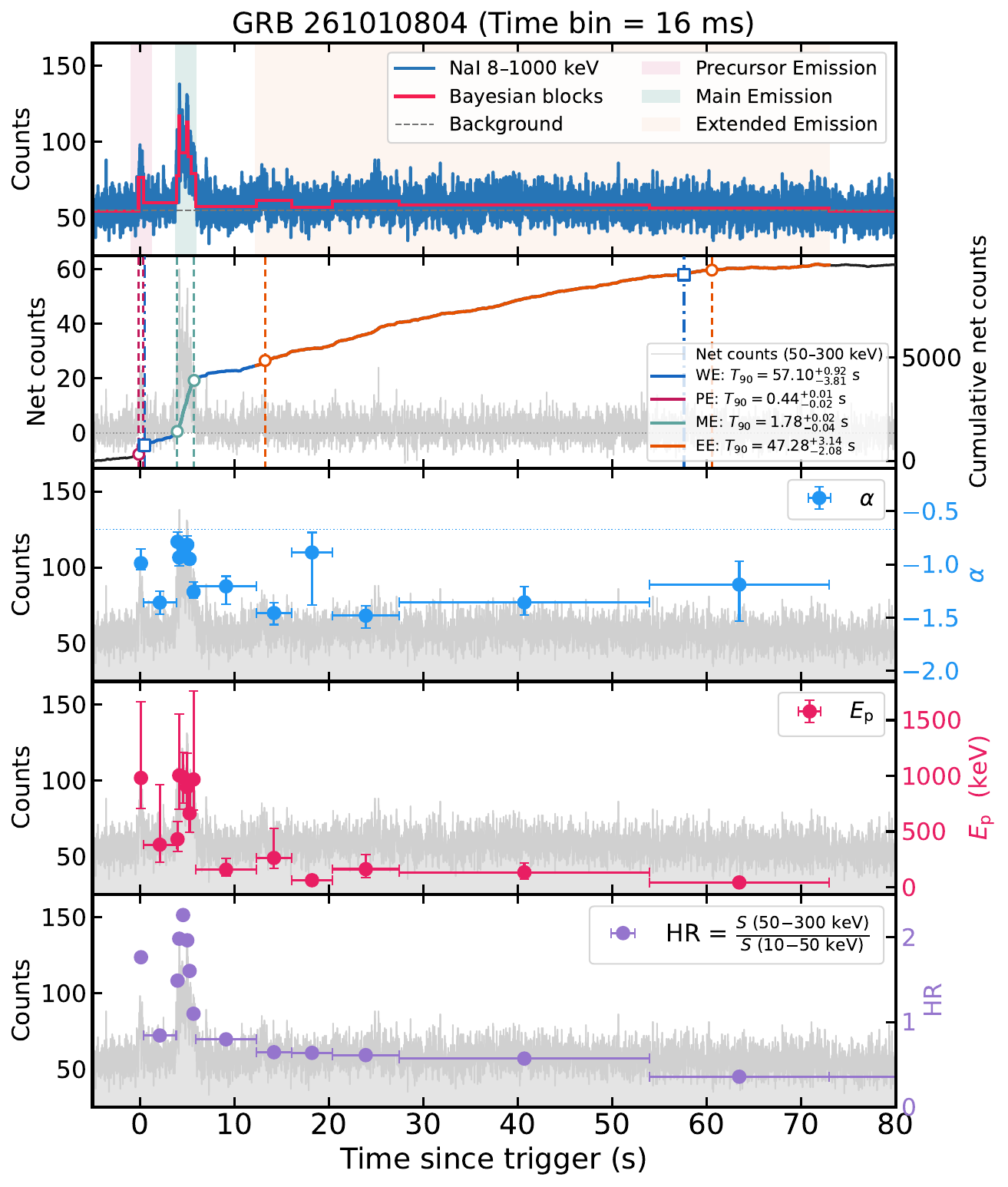}
	\caption{The light curves and spectrum evolution of GRB~261010A. The blue dotted line corresponds to the dead line of synchrotron radiation with $\alpha = -0.67$.}
	\label{figure:temporal evolution}
\end{figure}

Figure \ref{figure:temporal evolution} shows the 8--1000 keV Fermi/GBM light curve of GRB 261010A with a time bin of 0.016~s, together with its Bayesian blocks decomposition, which reveals three emission episodes separated by two QEs.
The temporal analysis results are listed in Table~\ref{table:episode_parameters}.
The whole emission (WE) spans a duration of $T_{\rm 100,WE}=73.072^{+0.256}_{-0.704}$~s. 
The brightest pulse component is defined as the ME, which has a duration of $T_{\rm 100,ME}=2.08^{+0.066}_{-0.032}$~s. 
Interestingly, a possible PE is detected prior to the ME, with $T_{\rm 100,PE}=0.512^{+0.051}_{-0.032}$~s, and is separated from ME by the QE1 $T_{\rm 100,QE1}=3.472$~s.
Following the ME, a EE component with $T_{\rm 100,EE}=60.624^{+0.273}_{-0.761}$~s is observed, and is separated from ME by the QE2 $T_{\rm 100,QE2}=6.384$~s.
The combination of a short PE, a short ME, and a EE suggests that this burst is a three-episode GRB.
This temporal behavior is relatively rare among GRBs and bears similarities to those of Type I-L GRBs, such as GRB 060614, GRB 211211A, and GRB 230307A, particularly in the short $T_{\rm 100,PE}$ and $T_{\rm 100,QE}$.
These similarities make GRB 261010A a Type I-L GRB candidate.

To enable a direct comparison with the $T_{90}$ of other GRBs, we calculated $T_{90}$ for each episode using the background-subtracted 50--300 keV light curve with 0.016 s resolution.
The cumulative counts for each episode begin at the corresponding episode start.
For each episode, we determined the times at which the cumulative net counts reached 5\% and 95\% of the phase total and defined $T_{90}=t_{95}-t_{5}$, as shown in Figure \ref{figure:temporal evolution}.
The results are listed in Table~\ref{table:episode_parameters}, with $T_{90,\rm PE}=0.44^{+0.01}_{-0.02}$~s, $T_{90,\rm ME}=1.78^{+0.02}_{-0.04}$~s, $T_{90,\rm EE}=47.28^{+3.14}_{-2.08}$~s, and $T_{90,\rm WE}=57.10^{+0.92}_{-3.81}$~s.
The 1$\sigma$ uncertainties were estimated from $10^5$ Poisson bootstrap realizations.

\subsubsection{Spectral Lag} \label{subsubsec:lag}

\begin{figure}[htb!]
	\centering
	\includegraphics[angle=0,scale=0.58]{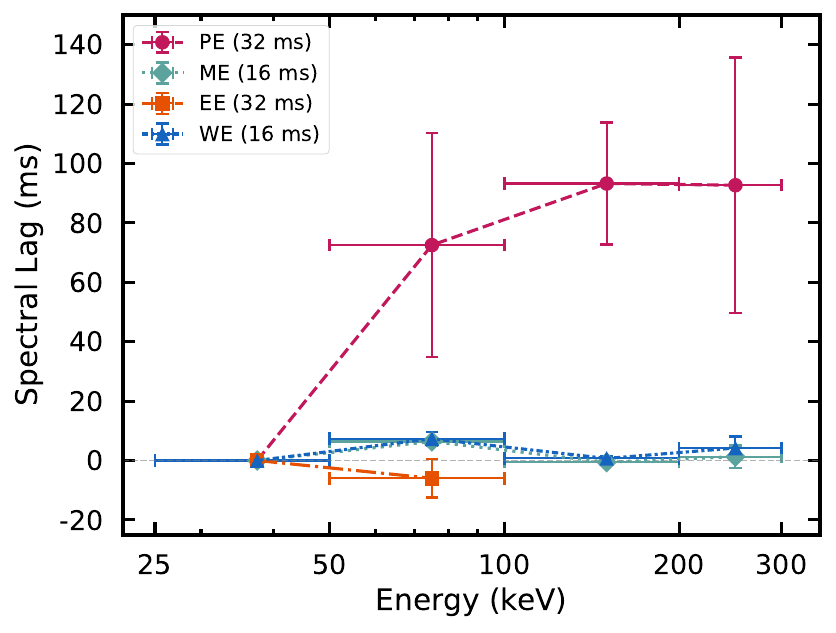}
	\caption{The spectral lag evolution of GRB 261010A.}
	\label{figure:spectral lag}
\end{figure}

The spectral lag is defined as the arrival-time delay of low-energy photons relative to high-energy photons \citep{1995A&A...300..746C}.
We measured the lags of the 50--100, 100--200, and 200--300 keV bands relative to the 25--50 keV reference band, and denote them as $\tau_{32}$, $\tau_{42}$, and $\tau_{52}$, respectively.
The light curves were binned with a time resolution of 0.016 s for the ME and WE, and 0.032 s for the PE and EE.
The spectral lags were measured using the cross-correlation function method, with details of the procedure and uncertainty estimation provided in \citep{2026ApJ..1003..142Z}.
For the EE, the $\tau_{42}$ and $\tau_{52}$ cannot be reliably determined.
The measured lags are shown in Figure~\ref{figure:spectral lag}.

We find that the episodes of GRB~261010A do not share a common lag behavior.
For the ME, $\tau_{32}=6.4\pm0.2$~ms, $\tau_{42}=-0.6\pm0.4$~ms, and $\tau_{52}=1.3\pm3.8$~ms.
For the WE, $\tau_{32}=7.3\pm2.3$~ms, $\tau_{42}=0.7\pm0.6$~ms, and $\tau_{52}=4.2\pm3.9$~ms.
These values are all close to zero and show no systematic increase with energy, which is characteristic of Type I GRBs, whereas Type II GRBs usually show lags of several hundreds to thousands of milliseconds \citep{2006MNRAS.367.1751Y,2015MNRAS.446.1129B}.
In contrast, the PE shows a positive, energy-dependent lags, suggesting that it is distinct from the ME.
This behavior supports the merger origin inferred from the $EPI$.

\subsubsection{Minimum Variability Timescale} \label{subsubsec:mvt}

The MVT represents the shortest resolvable variability timescale and typically corresponds to the rise time of the shortest pulse, which follows the traditional approach adopted in previous studies \citep{2014ApJ...787...90G,2025ApJ...979...73W}.

Using 0.016 s binned Fermi/GBM light curves, we separately measured the MVT for each episode.
We employed the Bayesian block method to identify the shortest pulse within the PE, the ME, and the EE, and we denote their rise times as $T_{\rm MVT,PE}$, $T_{\rm MVT,ME}$, and $T_{\rm MVT,EE}$, respectively.
The 1$\sigma$ uncertainties were estimated from $10^5$ Poisson bootstrap realizations.
We obtain $T_{\rm MVT,PE} = 0.152^{+0.051}_{-0.016}$ s, $T_{\rm MVT,ME} = 0.04^{+0.066}_{-0.023}$ s, and $T_{\rm MVT,EE} = 0.6^{+2.658}_{-0.288}$ s.

Since there is currently no unified prescription for measuring the MVT of GRBs, we treat the values above as operational MVT estimates.
Several approaches have been proposed in the literature, including the full-width-at-half-maximum (FWHM) method \citep{2025A&A...702A..95M}, and wavelet-decomposition methods \citep{2014ApJ...787...90G,2015ApJ...811...93G}.
These studies found that different MVT estimators can correspond to the rise time of the shortest pulse, and our measurements show also no systematic difference from the FWHM-based results \citep{2026ApJ..1003..142Z}.

\subsection{Spectral Analysis} \label{subsec:prompt-spectral}
To investigate the spectral properties and evolution of the each episode, we performed time-integrated fits for the PE, ME, EE, and WE, and time-resolved fits for the 14 Bayesian block intervals.

Generally, the spectra of GRBs are non-thermal, and quasi-thermal components are detected in some bursts.
We therefore considered five spectral models, including the Band \citep{1997ApJ...486..928B}, cutoff power law (CPL), and power law (PL) models, as well as two hybrid models that incorporate a blackbody (BB) component, Band+BB and CPL+BB.
Band and CPL were adopted as the baseline models for the non-thermal emission, and PL was used when neither Band nor CPL provided a reliable constraint on the peak energy.
The preferred model was determined using the Bayesian Information Criterion (BIC), and models with unconstrained parameters were rejected.

The best-fit parameters and their 1$\sigma$ uncertainties are listed in Table~\ref{table:spectral-fit}.
The PE and ME have similarly hard spectra, with $E_{\rm p}\approx1$~MeV, higher than those of typical Type II GRBs and consistent with those of Type I GRBs \citep{2012ApJ...750...88Z}, whereas the EE is much softer, with $E_{\rm p}\approx0.1$~MeV.
The WE has an intermediate $E_{\rm p}\approx0.3$~MeV.

The time-resolved spectra follow a flux-tracking pattern.
During the ME, $E_{\rm p}$ and the hardness ratio (HR, defined as the ratio of the 50--300 keV to 10--50 keV fluxes) rise and fall with the flux, while spectral index $\alpha$ softens toward the end of the episode.
The EE remains soft throughout, with a hardness ratio that decreases steadily with time.

The spectral results also indicate that the PE is not the early part of the same emission event that produces the ME.
Across the first QE all three spectral parameters change markedly, with $\alpha$ softening from $-0.99$ to $-1.36$, $E_{\rm p}$ decreasing from 981 keV to $E_{\rm p,QE1} = 382$ keV, and the hardness ratio dropping from 1.76 to 0.84, so that the emission between the two episodes is much softer than either the PE or the ME.
When the ME sets in, all three parameters harden again, suggesting that the ME is powered by a new episode of central-engine activity rather than by a continuation of the PE.

We estimated the isotropic energy of each episode by
\begin{equation}\label{Eiso}
	E_{\rm iso} = \frac{4\pi D_{\rm L}^2 S_{\gamma}k}{(1+z)},
\end{equation}
where $D_{\rm L}$ is the luminosity distance, $S_{\gamma}$ is the fluence, and $k$ is the $k$-correction factor.
The values of $E_{\rm iso}$ are corrected to a common rest-frame energy band of 1--$10^{4}$ keV.
The $k$-correction factor is defined as
\begin{equation}\label{k}
	k = \frac{{\int_{1/(1 + z)}^{{10^4}/(1 + z)} {EN(E)dE} }}{{\int_{{e_{\min }}}^{{e_{\max }}} {EN(E)dE} }},
\end{equation}
where $e_{\rm min}=10$~keV and $e_{\rm max}=1000$~keV are the observational energy band of the fluence, and $N(E)$ denotes the photon spectrum of the GRB \citep{2007ApJ...660...16S}.
We assume a flat universe ($\Omega_{\rm k} = 0$) with the cosmological parameters $H_{0}=67.3$ km s$^{-1}$ Mpc$^{-1}$, $\Omega_{\rm M}=0.315$, and $\Omega_{\rm \Lambda}=0.685$.
The rest-frame peak energy and duration are calculated as $E_{\rm p,z} = E_{\rm p}(1 + z)$, $T_{\rm 90,z} = T_{90}/(1+z)$, and $T_{\rm 100,z} = T_{100}/(1+z)$.
The corresponding uncertainty is calculated using the error propagation formula.

Since the redshift of GRB~261010A has not been measured, we calculated the above rest frame parameters of GRB 261010A under the two candidate host galaxy redshifts, the results are listed in Table~\ref{table:episode_parameters}.
Adopting $z_{\rm host} = 0.785$, the PE carries only $E_{\rm iso,PE}/E_{\rm iso,ME} \approx 15\%$ and $E_{\rm iso,PE}/E_{\rm iso,WE} \approx 9\%$ of the isotropic energy.
If the nearby galaxy at $z_{\rm host} = 0.07$ is the host instead, the two energy ratios become 17\% and 10\%.
Although the PE has a spectral hardness comparable to that of the ME, it releases substantially less energy.
\begin{table*}[htbp]
	\centering
	\caption{Observer and rest frame parameters with 1$\sigma$ uncertainties for each episode of GRB~261010A.}
	\label{table:episode_parameters}
	\scriptsize
	\setlength{\tabcolsep}{5pt}
	\renewcommand{\arraystretch}{1.2}
	
	\resizebox{\textwidth}{!}{%
		\begin{tabular}{@{}lcccc@{}}
			\hline\hline
			Parameters & PE & ME & EE & WE \\
			\hline
			
			\multicolumn{5}{@{}l}{\textit{Observer frame}} \\
			\hline
			
			$T_{100}$ interval [s]
			& $[-0.128,\ 0.384]$
			& $[3.856,\ 5.936]$
			& $[12.320,\ 72.944]$
			& $[-0.128,\ 72.944]$ \\
			
			$T_{100}$ [s]
			& $0.512^{+0.051}_{-0.032}$
			& $2.080^{+0.066}_{-0.032}$
			& $60.624^{+0.273}_{-0.761}$
			& $73.072^{+0.256}_{-0.704}$ \\
			
			$T_{90}$ interval [s]
			& $[-0.102,\ 0.338]$
			& $[3.968,\ 5.748]$
			& $[13.266,\ 60.546]$
			& $[0.505,\ 57.605]$ \\
			
			$T_{90}$ [s]
			& $0.44^{+0.01}_{-0.02}$
			& $1.78^{+0.02}_{-0.04}$
			& $47.28^{+3.14}_{-2.08}$
			& $57.10^{+0.92}_{-3.81}$ \\
			
			$T_{\rm MVT}$ [s]
			& $0.152^{+0.051}_{-0.016}$
			& $0.040^{+0.066}_{-0.023}$
			& $0.600^{+2.658}_{-0.288}$
			& $0.040^{+0.066}_{-0.023}$ \\
			
			$\tau_{32}$ [ms]
			& $72.53\pm37.74$
			& $6.41\pm0.16$
			& $-5.99\pm6.52$
			& $7.33\pm2.29$ \\
			
			$\alpha$ (model)
			& $-0.99^{+0.13}_{-0.06}\ (\mathrm{Band})$
			& $-0.94^{+0.04}_{-0.04}\ (\mathrm{CPL})$
			& $-1.34^{+0.08}_{-0.13}\ (\mathrm{CPL})$
			& $-1.37^{+0.05}_{-0.06}\ (\mathrm{CPL})$ \\
			
			$E_{\rm p}$ [keV]
			& $980.9^{+684.7}_{-271.5}$
			& $970.0^{+198.1}_{-126.1}$
			& $98.8^{+49.7}_{-27.0}$
			& $331.8^{+130.0}_{-100.5}$ \\
			
			Fluence [$10^{-7}\,\mathrm{erg\,cm^{-2}}$]
			& $5.31^{+1.56}_{-0.90}$
			& $41.90^{+14.47}_{-11.67}$
			& $43.24^{+2.81}_{-3.35}$
			& $96.21^{+43.24}_{-31.55}$ \\
			
			\hline
			\multicolumn{5}{@{}l}{%
				\textit{Rest frame at $z_{\rm host}=0.07$ ($z_{\rm host}=0.785$)}} \\
			\hline
			
			$T_{100,z}$ [s]
			& $0.48^{+0.05}_{-0.03}\ (0.29^{+0.03}_{-0.02})$
			& $1.94^{+0.06}_{-0.03}\ (1.17^{+0.04}_{-0.02})$
			& $56.66^{+0.26}_{-0.71}\ (33.96^{+0.15}_{-0.43})$
			& $68.29^{+0.24}_{-0.66}\ (40.94^{+0.14}_{-0.39})$ \\
			
			$T_{90,z}$ [s]
			& $0.41\pm0.01\ (0.25\pm0.01)$
			& $1.67^{+0.01}_{-0.03}\ (1.00^{+0.01}_{-0.02})$
			& $44.19^{+2.93}_{-1.94}\ (26.49^{+1.76}_{-1.16})$
			& $53.37^{+0.86}_{-3.56}\ (31.99^{+0.52}_{-2.13})$ \\
			
			$E_{\rm p,z}$ [keV]
			& $1049.6^{+732.6}_{-290.5}\ (1751^{+1222}_{-485})$
			& $1037.9^{+212.0}_{-134.9}\ (1731^{+354}_{-225})$
			& $105.7^{+53.2}_{-28.9}\ (176^{+89}_{-48})$
			& $355.0^{+139.1}_{-107.6}\ (592^{+232}_{-179})$ \\
			
			$k$-correction
			& $2.11^{+0.64}_{-0.31}\ (1.90^{+0.49}_{-0.22})$
			& $1.58^{+0.19}_{-0.12}\ (1.58^{+0.19}_{-0.12})$
			& $1.17^{+0.05}_{-0.07}\ (1.19^{+0.06}_{-0.08})$
			& $1.17^{+0.07}_{-0.05}\ (1.18^{+0.06}_{-0.05})$ \\
			
			$E_{\rm iso}$ [$10^{50}\,\mathrm{erg}$]
			& $0.135^{+0.060}_{-0.029}\ (17.3^{+6.9}_{-3.5})$
			& $0.797^{+0.292}_{-0.223}\ (113.5^{+41.4}_{-32.7})$
			& $0.611^{+0.052}_{-0.047}\ (88.2^{+7.9}_{-7.8})$
			& $1.360^{+0.617}_{-0.445}\ (194.9^{+88.5}_{-64.2})$ \\
			
			$EHD$
			& $85.0\ (26.3)$
			& $20.5\ (6.1)$
			& $0.43\ (0.13)$
			& $0.96\ (0.28)$ \\
			
			$I_{\rm SVM}$
			& $5.93\ (4.49)$
			& $4.74\ (3.23)$
			& $-0.59\ (-2.10)$
			& $1.59\ (0.08)$ \\
			
			\hline
		\end{tabular}%
	}
\end{table*}

\section{Physical Origin} \label{subsec:origin}

Beyond $T_{90}$, SGRBs and LGRBs differ in spectral lag, spectral hardness, and MVT, but these criteria are limited for long Type I GRBs owing to overlap with Type II GRBs.
For GRB~261010A the individual criteria are inconclusive, as shown in Figure~\ref{figure:classification-episodes}.
The PE and ME are consistent with SGRBs in the $HR$--$T_{90}$, $E_{\rm p}$--$T_{90}$, and $T_{\rm MVT}$--$T_{90}$ planes, whereas the EE and WE are consistent with LGRBs, as also seen in SGRBs with EE \citep{2025MNRAS.544..548D}.
The ME and WE have near-zero lags, whereas the PE only shows slightly larger positive lags, which nevertheless remain compatible with the SGRBs.

\begin{figure}[htb!]
	\centering
	\includegraphics[angle=0,scale=0.59]{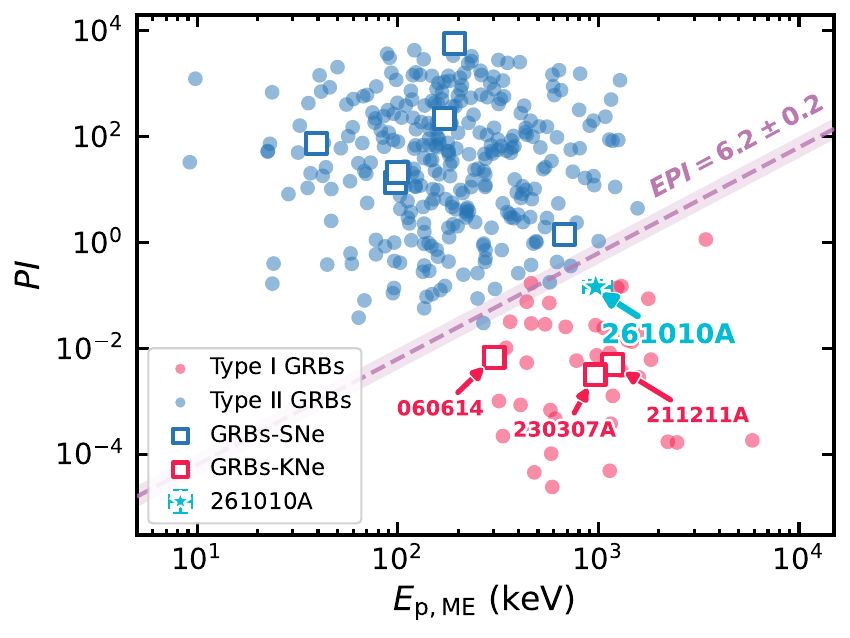}
	\caption{The $PI$--$E_{\rm p,ME}$ plane.
		Type I and Type II GRBs are shown in red and blue, and open squares mark GRBs associated with SNe and KNe.
		The cyan star with the arrow marks GRB~261010A, and the dashed line corresponds to $EPI=6.2\pm0.2$.}
	\label{figure:epi}
\end{figure}

In addition, \citet{2026ApJ..1003..142Z} recently proposed a more accurate precursor-based diagnostic to distinguish Type I from Type II GRBs.
They defined the dimensionless precursor index as $PI=(T_{\rm 100,PE}/ {\rm s})(T_{\rm 100,QE1}/{\rm s})^{1/2}(T_{\rm MVT,PE}/{\rm s})$ and introduced the dimensionless $E_{\rm p,ME}$--precursor index, $EPI=\log_{10}[(E_{\rm p,ME}/{\rm keV})^{2}/PI]$.
Type I and Type II GRBs occupy distinct regions in the $PI$--$E_{\rm p,ME}$ plane, with $EPI>6.2$ corresponding to Type I GRBs.
As shown in Figure~\ref{figure:epi}, GRB~261010A lies within the Type I population with $EPI=6.81^{+0.185}_{-0.188}$, a result that is consistent with the three confirmed Type I-L GRBs with KNe associations and supports a merger origin.

\begin{figure*}[htb!]
	\centering
	\includegraphics[angle=0,scale=0.55]{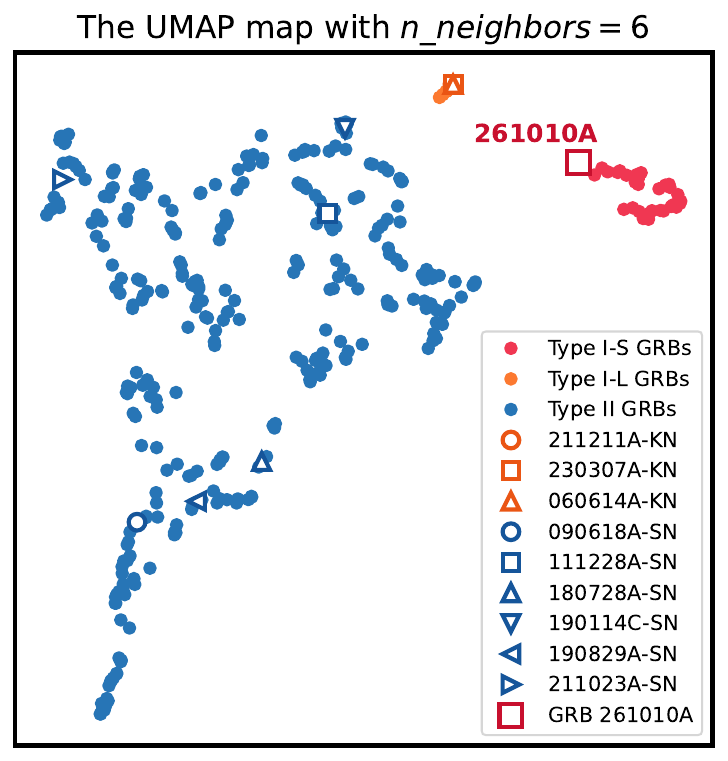}
	\includegraphics[angle=0,scale=0.55]{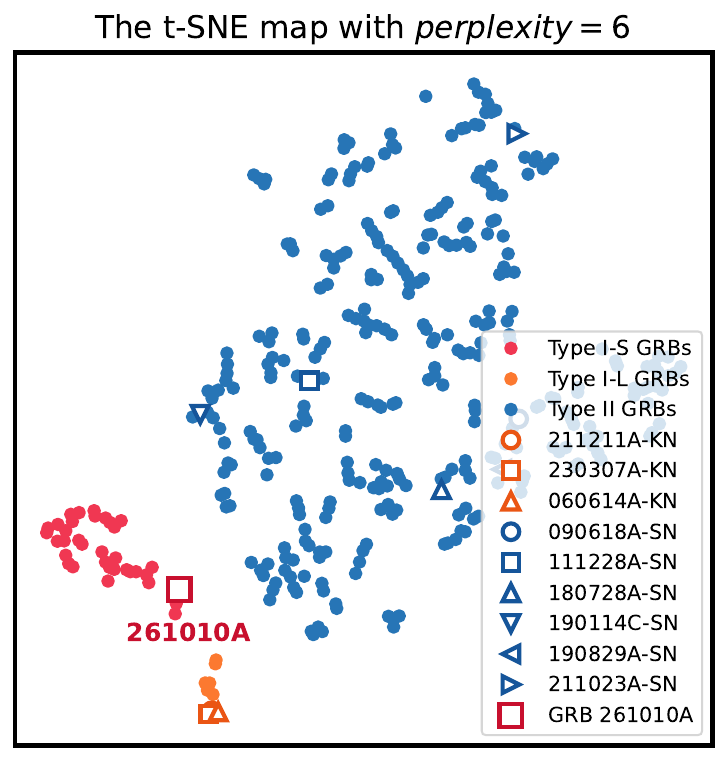}
	\caption{UMAP and t-SNE maps of the nine parameters used in \citet{2026ApJ..1003..142Z}. Two projections were computed with $n_{\rm neighbors}=6$ and $perplexity = 6$. Red, orange, and blue points show Type I-S, Type I-L, and Type II GRBs, respectively.}
	\label{figure:machine-learning}
\end{figure*}

To further assess how GRB~261010A is classified within the machine learning classification of \citet{2026ApJ..1003..142Z}, we projected its nine prompt emission parameters ($T_{\rm 100,PE}$, $T_{\rm 100,ME}$, $T_{\rm 100,WE}$, $T_{\rm 100,QE1}$, $T_{\rm MVT,PE}$, $T_{\rm MVT,ME}$, $\tau_{\rm 32,ME}$, $\tau_{\rm 32,WE}$, and $E_{\rm p,ME}$) onto their t-SNE and UMAP maps.
As shown in Figure~\ref{figure:machine-learning}, both projections place GRB~261010A within the broad Type I population, which is supported mainly by the joint behavior of the nine parameters.
However, both projections classify GRB~261010A as Type I-S rather than Type I-L, placing it near the edge of the Type I-S region adjacent to
the Type I-L population.
According to the empirical criterion of \citet{2026ApJ..1003..142Z}, $T_{\rm 100,ME}$ and $T_{\rm 100,WE}$ are the main diagnostics used to distinguish Type I-S and Type I-L GRBs; the Type I-L subclass requires $T_{\rm 100,ME}>2$~s and $T_{\rm 100,WE}>10$~s.
GRB~261010A has $T_{\rm 100,ME}=2.08$~s and $T_{\rm 100,WE}=73.07$~s, so it satisfies this criterion despite both machine learning projections placing it near the Type I-S population.
Although this conflict does not affect the inference of a Type I origin, it shows that the empirical boundary between the two subclasses is not clearly defined.

The ambiguity is most severe near $T_{\rm 100,ME}\sim2$~s, where the burst resembles an SGRB with EE, and even for SGRB with EE sources the assignment to Type I-L or Type I-S is not well defined.
However, GRB~261010A also has a PE and a QE, making its classification more ambiguous.
We suggest that the machine learning result may be due to the limited number of similar Type I-L GRBs in the training sample, which could bias the projection toward the more populated Type I-S region.
However, this interpretation requires validation with a larger sample in the future.
Therefore, we suggest regarding GRB~261010A as a Type I-L GRB at present and note that the boundary between Type I-S and Type I-L will become clearer as more such bursts are confirmed.
Regardless of its subclass, GRB~261010A remains within the Type I population, so its classification within the Type I population remains unchanged.

If the redshift is known, the $E_{\rm p,z}$--$E_{\rm iso}$ correlation provides an additional diagnostic, since Type I and Type II GRBs follow distinct correlations \citep{2002A&A...390...81A,2012ApJ...750...88Z,2023ApJ...950...30Z}.
Based on this distinction, \citet{2020MNRAS.492.1919M} introduced the energy-hardness ($EH=E_{\rm p,z,2}E_{\rm iso,51}^{-0.4}$) and energy-hardness-duration ($EHD=EH/T_{90,z}^{0.5}$) parameters to distinguish Type I and Type II GRBs, with $EHD>2.6$ corresponding to Type I GRBs.
\citet{2026ApJ..1001L...3Z} constructed a gold-standard GRB sample and trained a linear SVM classifier, with $I_{\rm SVM}>0$ corresponding to Type I GRBs.

\begin{figure}[htb!]
	\centering
	\includegraphics[angle=0,scale=0.5]{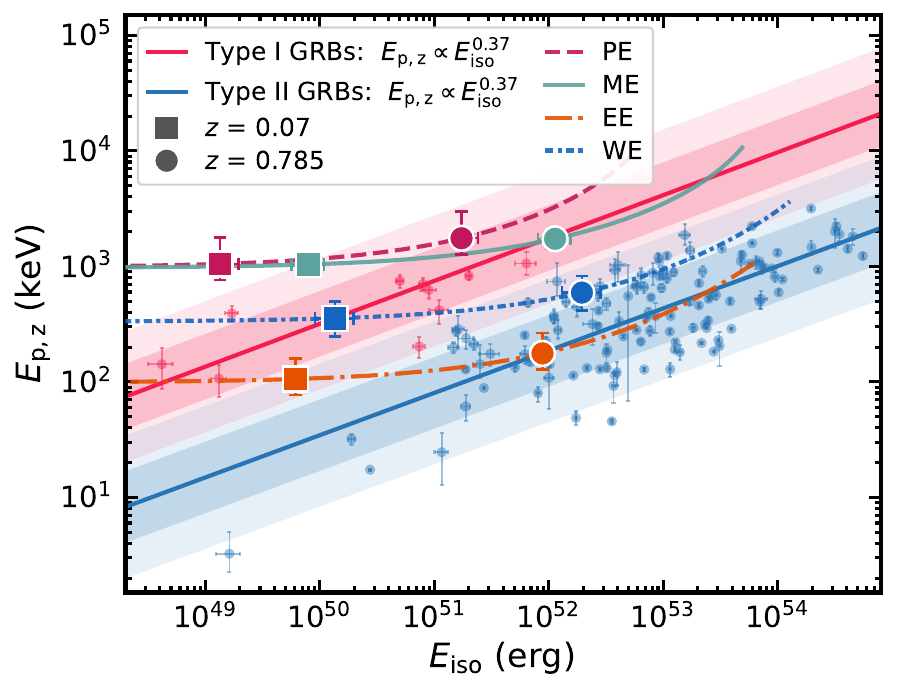}\\
	\includegraphics[angle=0,scale=0.5]{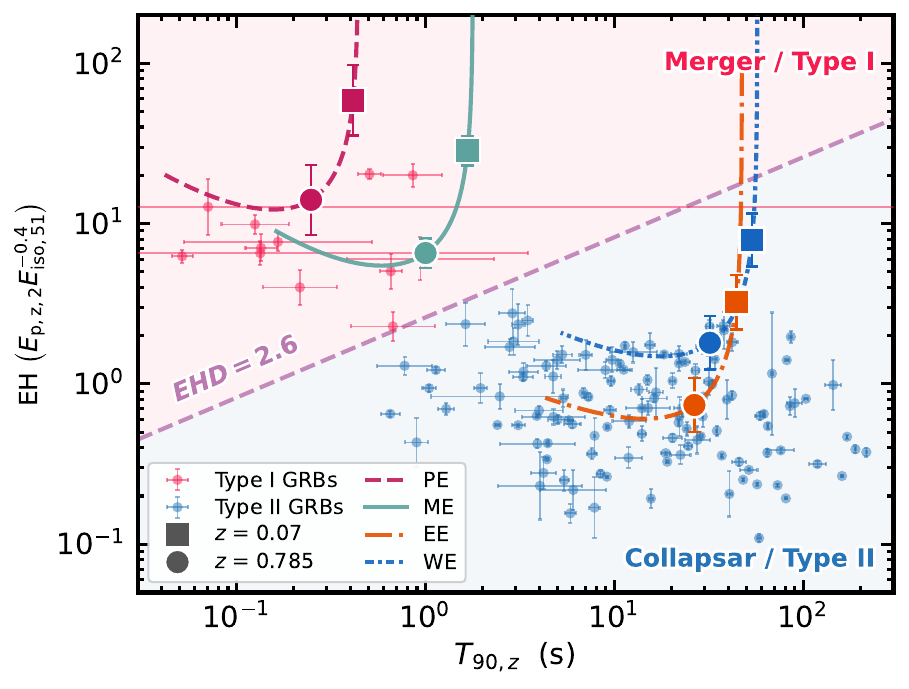}\\
	\includegraphics[angle=0,scale=0.5]{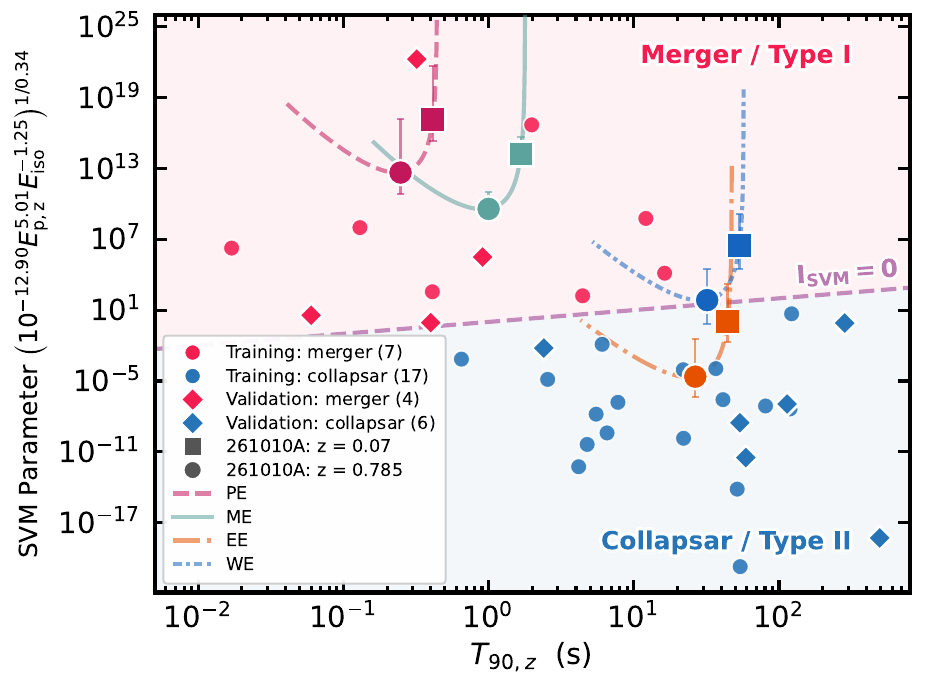}
	\caption{The $E_{\rm p,z}$--$E_{\rm iso}$, $EH$--$T_{90}$, and ${\rm SVM}$--$T_{90}$ planes. $I_{\rm SVM}={\rm SVM} / T_{\rm 90,z}$.
	The dark pink, teal, orange, and blue symbols show the PE, ME, EE, and WE of GRB~261010A, respectively, while squares and circles mark $z_{\rm host}=0.07$ and $0.785$.
	The colored lines in all three panels follow each episode as the redshift varies from 0.001 to 10.}
	\label{figure:Epz-Eiso}
\end{figure}

As shown in Figure~\ref{figure:Epz-Eiso}, the PE and the ME follow the Type I correlation at both assumed redshifts.
At $z_{\rm host}=0.07$, both EE and WE lie on the Type I population, whereas at $z_{\rm host}=0.785$, they move close to the Type II population. 
In the $EH$--$T_{\rm 90,z}$ plane, the PE and ME are also classified as Type I at both redshifts, with $EHD=85.0$ and $20.5$ at $z_{\rm host}=0.07$, and $26.3$ and $6.1$ at $z_{\rm host}=0.785$, whereas the EE and WE are classified as Type II at both redshifts, with $EHD=0.43$ and $0.96$ at $z_{\rm host}=0.07$, and $0.13$ and $0.28$ at $z_{\rm host}=0.785$.
In the $SVM$--$T_{\rm 90,z}$ plane, the PE and ME are unambiguously classified as Type I at both redshifts, with $I_{\rm SVM}=5.93$ and $4.74$ at $z_{\rm host}=0.07$, and $4.49$ and $3.23$ at $z_{\rm host}=0.785$. 
Interestingly, the WE is classified as Type I at both redshifts, whereas at $z_{\rm host}=0.785$, its SVM score is close to the classification boundary.
This is notable because the WE includes the soft EE, whose own index is negative, and because the $EHD$ diagnostic places the WE below its classification boundary.
Taken together, as the redshift increases from 0.07 to 0.785, the classifications of all episodes remain unchanged apart from the EE and WE, which shift from Type I to Type II in the $E_{\rm p,z}$--$E_{\rm iso}$ plane.
These rest frame results provide further support for its merged origin.

Because the redshift of GRB 261010A has not been conclusively established, we further tested whether the classification conclusions depend on the adopted redshift. 
For each episode, we simulated the redshift continuously over the range $0.001 \le z \le 10$ and followed its track on the $E_{\rm p,z}$--$E_{\rm iso}$, $EH$--$T_{\rm 90,z}$, and $SVM$--$T_{\rm 90,z}$ planes.
In the $E_{\rm p,z}$--$E_{\rm iso}$ plane, the PE and ME tracks remain follow the Type I correlation throughout, whereas the EE and WE tracks cross the Type I relation and move toward the Type II locus at intermediate redshifts.
In the $EH$--$T_{\rm 90,z}$ plane, the PE and ME also maintain $EHD>2.6$ throughout, while the EE and WE tracks cross the $EHD=2.6$ boundary.
In the $SVM$--$T_{\rm 90,z}$ plane, the PE and ME remain at $I_{\rm SVM}>3.2$ throughout. 
Therefore, the Type I classification of the ME is independent of the adopted redshift. 
All six time-resolved ME spectra exhibit the same behavior, remaining Type I across the entire redshift range according to both the $EHD$ and $I_{\rm SVM}$ classifications.
The EE track crosses both the $EHD=2.6$ and $I_{\rm SVM}=0$ boundaries, further indicating that the EE should not be used as the primary classification signal.
Interestingly, the WE track crosses the $EHD=2.6$ boundary, whereas $I_{\rm SVM}$ remains positive across the entire redshift range.

Beyond the prompt emission classification, the multi-band follow-up observations may provide additional constraints on the progenitor of GRB 261010A.
\citet{2016ApJ...828...36D,2025JHEAp..4700384L} proposed that X-ray plateau properties and the residuals of the Amati and Dainotti relations \citep{2008MNRAS.391L..79D,2016ApJ...825L..20D,2020ApJ...904...97D} can be used to place complementary constraints on GRB progenitors.
Motivated by these diagnostics, we fitted the Swift/XRT afterglow light curve with both a single PL and a smooth broken PL. 
The BIC favours the single PL model, with the decay indices derived from both fits being close to 1 and therefore outside the typical plateau regime, indicating no evidence for a plateau in the XRT data.
Unfortunately, the absence of a detected plateau prevents us from applying the Dainotti relation and its residual diagnostics to GRB~261010A.

Furthermore, a tentative $H$-band excess close to the detection limit was reported from LBT observations, while a candidate $J$-band source reported from subsequent Keck/MOSFIRE observations was later withdrawn \citep{2026GCN.45952....1M,2026GCN.45957....1R,2026GCN.45975....1R}.
The radio observations provide only upper limits \citep{2026GCN.45953....1D,2026GCN.45961....1S}.
These observations therefore neither establish nor exclude the presence of an associated KN.

Interestingly, two candidate host galaxies have been reported at $z_{\rm host}=0.07$ and $z_{\rm host}=0.785$, with projected offsets of 34.5~kpc and 16~kpc, respectively, and both have chance-association probabilities of order 1\% \citep{2026GCN.45912....1C,2026GCN.45928....1C}.
Both projected offsets are larger than is typical of Type II GRBs and are consistent with the Type I GRBs, which favors a merger origin \citep{2020ApJ...897..154L,2026ApJ..1009...50S}.

\section{Conclusions} \label{sec:conclusions}

In this work, we have presented a detailed analysis of the prompt emission of GRB 261010A, a LGRB with $T_{90}=53.5\pm2.1$~s detected by Fermi/GBM.
The light curve consists of a short PE, a short QE, a short and bright ME, and a long EE.
Although this long total duration would conventionally suggest a collapsar origin, the short PE and the short QE are characteristic of long Type I GRBs.

The PE and ME have similarly hard spectra, with $E_{\rm p,PE}=981$~keV and $E_{\rm p,ME}=970$~keV, whereas the EE is much softer, with $E_{\rm p,EE}=99$~keV.
Across the first QE, $\alpha$, $E_{\rm p}$, and the hardness ratio all decrease and then rise again at the onset of the ME, which suggests that the ME is powered by a new episode of central-engine activity rather than by a continuation of the PE.

The ME and the WE show near-zero spectral lags, as well as the PE and the ME have short MVTs, hard spectra, consistent with typical Type I GRBs.
Using the $T_{\rm 100,PE}$, $T_{\rm 100,QE1}$, $T_{\rm MVT,PE}$, and $E_{\rm p,ME}$, we obtain $EPI=6.81^{+0.185}_{-0.188}$, which supports its classification within the Type I population.
Because of its short ME, the t-SNE and UMAP maps classify GRB~261010A in the Type I-S subclass, which prompted us to examine the definitions of Type I-L and Type I-S GRBs.
Taking into account the possible effect of the training sample on the machine learning classification, together with its ME longer than 2~s and its long WE, we still classify GRB~261010A as a Type I-L GRB candidate.

At both candidate redshifts, the PE and ME follow the Type I $E_{\rm p,z}$--$E_{\rm iso}$ relation and lie on the Type I side of both the $EHD=2.6$ and $I_{\rm SVM}=0$ boundaries.
When the redshift is varied from $0.001$ to $10$, the PE and ME tracks retain $EHD>2.6$ and $I_{\rm SVM}>0$, so their Type I classification is independent of redshift. 
The WE lies below $EHD=2.6$ at both candidate redshifts but retains positive $I_{\rm SVM}$.
Interestingly, the WE track crosses the $EHD=2.6$ threshold, while $I_{\rm SVM}$ remains positive over $0.001\le z\le10$.

In summary, a Type I classification for GRB~261010A is jointly supported by short MVTs, hard spectra, and near-zero spectral lags, and a large EPI, together with $E_{\rm p,z}$--$E_{\rm iso}$, $EHD$, and $I_{\rm SVM}$ diagnostics.
Additionally, the possible associations with two nearby galaxies, together with their host galaxy redshifts, provide support for a merger origin.
Although no associated KN has yet been observed for GRB~261010A, these properties are consistent with those of Type I GRBs.
Its $EPI$ value of $6.81^{+0.185}_{-0.188}$, derived solely from prompt emission properties, may provide early supporting evidence and help draw attention to long-duration merger candidates before a redshift or host galaxy becomes available.
Applying this diagnostic to larger samples may identify more long Type I GRBs, clarify the connection among the PE, ME, and EE, and guide rapid follow-up observations searching for KNe, GWs, and host galaxy counterparts.

\begin{acknowledgments}
We thank the anonymous reviewers for their insightful comments/suggestions.
We acknowledge the use of public data and software provided by the Fermi Science Support Center. 
This work was supported by the National Natural Science Foundation of China (No. 12273122), National Astronomical Data Center, the Greater Bay Area (No. 2024B1212080003), and the science research grants from the China Manned Space Project (No. CMS-CSST-2025-A13).
F.-W.Z. acknowledges the support from the National Natural Science Foundation of China (No. 12463008). 

\end{acknowledgments}

\facilities{Fermi (GBM)}
\software{Astropy \citep{2022ApJ...935..167A}, HEASOFT, GBM Data Tools}

\clearpage
\appendix
\restartappendixnumbering


\section{Spectral Fit Results} \label{appendixsec:special-fit}
The best-fit results and their 1$\sigma$ uncertainties for the time-integrated and time-resolved spectra of GRB~261010A are listed in Table~\ref{table:spectral-fit}.
The two QEs between the PE and the ME and between the ME and the EE are labelled QE1 and QE2, respectively.
For each interval the best-fitting model selected by the lowest BIC.
To quantify the relative preference among the considered spectral models, we list $\Delta{\rm BIC}={\rm BIC}_{\rm second}-{\rm BIC}_{\rm best}$, where ${\rm BIC}_{\rm second}$ is the second-lowest BIC among the candidate models for the same time interval.
On the conventional scale, $2\le\Delta{\rm BIC}<6$ indicates positive evidence, $6\le\Delta{\rm BIC}<10$ strong evidence, and $\Delta{\rm BIC}\ge10$ very strong evidence against the model with the higher BIC.

\begin{table*}[ht!]
	\caption{Spectral fit results of GRB~261010A}
	\centering
	\label{table:spectral-fit}
	\scriptsize
	\setlength{\tabcolsep}{3pt}
	\renewcommand{\arraystretch}{1.2}
	\begin{tabular}{lcccccccc}
		\hline\hline
		Time interval & Model & $\alpha$ & $\beta$ & $E_{\rm p}$ & Flux & Fluence & $\Delta$BIC & PGSTAT/dof \\
		(s) & & & & (keV) & $(10^{-7}\,{\rm erg\,cm^{-2}\,s^{-1}})$ & $(10^{-7}\,{\rm erg\,cm^{-2}})$ & & \\
		\hline
		\multicolumn{9}{l}{\it Time-integrated} \\
		\hline
		$[-0.128,\,0.384]$ (PE) & Band & $-0.99^{+0.13}_{-0.06}$ & $-2.18^{+0.29}_{-0.21}$ & $980.9^{+684.7}_{-271.5}$ & $10.41^{+3.05}_{-1.76}$ & $5.31^{+1.56}_{-0.90}$ & 127.18 & 475.87/443 \\
		$[3.856,\,5.936]$ (ME) & CPL & $-0.94^{+0.04}_{-0.04}$ & -- & $970.0^{+198.1}_{-126.1}$ & $20.14^{+6.96}_{-5.61}$ & $41.90^{+14.47}_{-11.67}$ & 12.76 & 462.97/444 \\
		$[12.320,\,72.944]$ (EE) & CPL & $-1.34^{+0.08}_{-0.13}$ & -- & $98.8^{+49.7}_{-27.0}$ & $0.71^{+0.05}_{-0.06}$ & $43.24^{+2.81}_{-3.35}$ & 59.06 & 673.22/444 \\
		$[-0.128,\,72.944]$ (WE) & CPL & $-1.37^{+0.05}_{-0.06}$ & -- & $331.8^{+130.0}_{-100.5}$ & $1.32^{+0.59}_{-0.43}$ & $96.21^{+43.24}_{-31.55}$ & 5.90 & 745.75/444 \\
		\hline
		\multicolumn{9}{l}{\it Time-resolved} \\
		\hline
		$[0.384,\,3.856]$ (QE1) & CPL & $-1.36^{+0.10}_{-0.11}$ & -- & $381.8^{+539.8}_{-160.9}$ & $1.72^{+1.70}_{-1.02}$ & $5.99^{+5.92}_{-3.55}$ & 94.18 & 423.35/444 \\
		$[3.856,\,4.128]$ & CPL & $-0.79^{+0.09}_{-0.17}$ & -- & $431.1^{+160.0}_{-112.0}$ & $8.69^{+14.82}_{-5.56}$ & $2.35^{+4.00}_{-1.50}$ & 147.39 & 472.33/444 \\
		$[4.128,\,4.224]$ & Band & $-0.93^{+0.14}_{-0.08}$ & $-4.76^{+1.08}_{-2.01}$ & $1003.5^{+553.2}_{-305.4}$ & $27.96^{+2.55}_{-2.34}$ & $2.52^{+0.23}_{-0.21}$ & 15527.32 & 443.32/443 \\
		$[4.224,\,4.944]$ & Band & $-0.84^{+0.06}_{-0.07}$ & $-2.86^{+0.20}_{-0.95}$ & $988.7^{+223.8}_{-231.4}$ & $25.87^{+1.16}_{-1.47}$ & $18.63^{+0.84}_{-1.06}$ & 682.77 & 462.16/443 \\
		$[4.944,\,5.104]$ & CPL & $-0.82^{+0.08}_{-0.11}$ & -- & $899.2^{+305.6}_{-229.8}$ & $31.31^{+30.79}_{-17.31}$ & $5.01^{+4.93}_{-2.77}$ & 4559.35 & 473.01/444 \\
		$[5.104,\,5.440]$ & Band & $-0.95^{+0.15}_{-0.05}$ & $-4.67^{+1.05}_{-2.04}$ & $663.0^{+346.1}_{-172.4}$ & $18.16^{+5.87}_{-3.68}$ & $6.17^{+2.00}_{-1.25}$ & 1984.68 & 438.26/443 \\
		$[5.440,\,5.936]$ & Band & $-1.26^{+0.09}_{-0.06}$ & $-3.46^{+0.77}_{-0.54}$ & $967.7^{+793.1}_{-276.3}$ & $11.41^{+0.69}_{-0.89}$ & $5.71^{+0.35}_{-0.45}$ & 426.55 & 476.61/443 \\
		$[5.936,\,12.320]$ (QE2) & CPL & $-1.21^{+0.10}_{-0.17}$ & -- & $156.8^{+99.5}_{-55.3}$ & $0.72^{+1.00}_{-0.42}$ & $4.59^{+6.38}_{-2.69}$ & 10.61 & 469.54/444 \\
		$[12.320,\,16.080]$ & CPL & $-1.46^{+0.10}_{-0.11}$ & -- & $262.4^{+264.6}_{-92.6}$ & $1.95^{+0.20}_{-0.26}$ & $7.32^{+0.74}_{-0.97}$ & 10.37 & 483.22/444 \\
		$[16.080,\,20.368]$ & CPL & $-0.89^{+0.19}_{-0.50}$ & -- & $62.0^{+42.3}_{-31.4}$ & $0.52^{+0.08}_{-0.09}$ & $2.22^{+0.33}_{-0.38}$ & 4.23 & 496.40/444 \\
		$[20.368,\,27.456]$ & CPL & $-1.48^{+0.10}_{-0.11}$ & -- & $161.7^{+128.5}_{-75.4}$ & $1.25^{+1.16}_{-0.66}$ & $8.87^{+8.26}_{-4.65}$ & 53.68 & 457.13/444 \\
		$[27.456,\,53.936]$ & CPL & $-1.36^{+0.15}_{-0.12}$ & -- & $133.4^{+81.6}_{-59.5}$ & $0.71^{+0.71}_{-0.48}$ & $18.82^{+18.69}_{-12.68}$ & 59.80 & 561.69/444 \\
		$[53.936,\,72.944]$ & CPL & $-1.19^{+0.22}_{-0.34}$ & -- & $42.1^{+28.2}_{-19.5}$ & $0.15^{+0.45}_{-0.12}$ & $2.81^{+8.55}_{-2.27}$ & 7.36 & 450.90/444 \\
		\hline\hline
	\end{tabular}
\end{table*}

\section{Traditional Classification} \label{appendixsec:traditional_classification}
\begin{figure}[htb!]
	\centering
	\includegraphics[angle=0,width=0.32\linewidth]{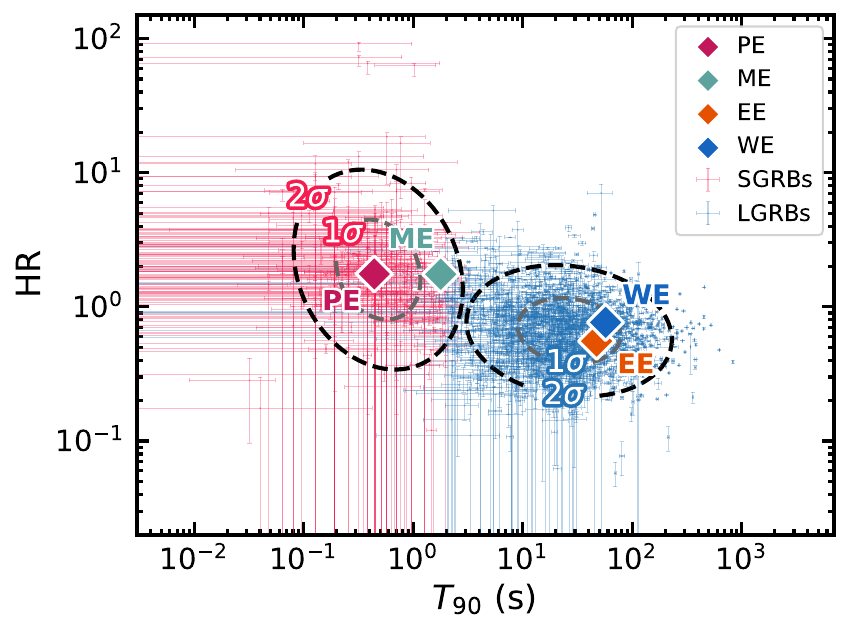}
	\includegraphics[angle=0,width=0.32\linewidth]{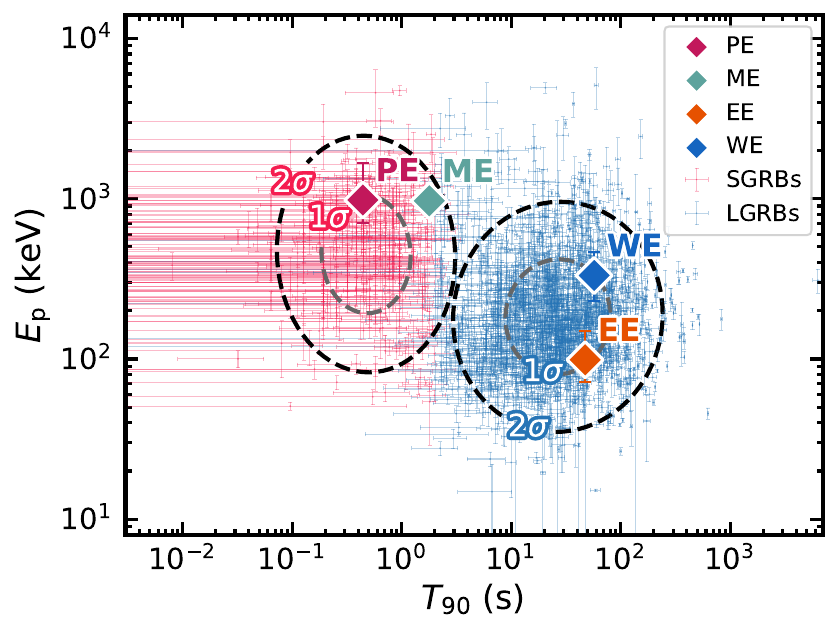}
	\includegraphics[angle=0,width=0.32\linewidth]{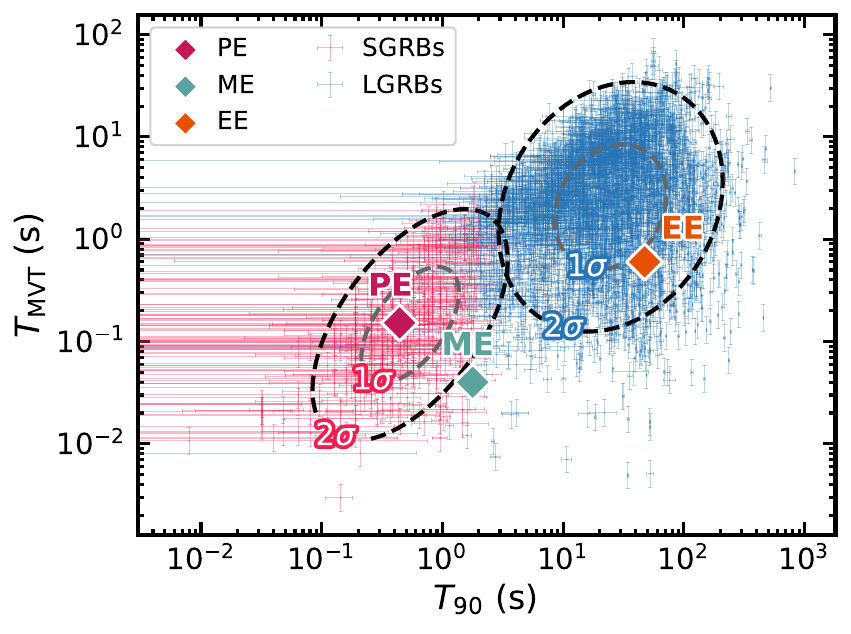}
	\caption{Positions of each episode of GRB~261010A in the $HR$--$T_{90}$, $E_{\rm p}$--$T_{90}$, and $T_{\rm MVT}$--$T_{90}$ planes. The SGRB (red) and LGRB (blue) samples are divided at $T_{90}=2$~s and shown with their confidence ellipses. Dark pink, teal, orange, and blue symbols mark the PE, ME, EE, and WE.}
	\label{figure:classification-episodes}
\end{figure}

Figure~\ref{figure:classification-episodes} shows the classification of each episode of GRB~261010A in the $HR$--$T_{90}$, $E_{\rm p}$--$T_{90}$, and $T_{\rm MVT}$--$T_{90}$ planes.
The PE and ME fall in the SGRB region, whereas the EE and WE overlap with the LGRB population.

\clearpage
\bibliography{ref}{}
\bibliographystyle{aasjournal}


\end{document}